\documentclass[reprint,onecolumn,aps,amsmath,amssymb,pra,superscriptaddress,floatfix,11pt, tightenlines]{revtex4-2}

\usepackage[dvipdfmx]{graphicx}
\usepackage{amsmath, amssymb, amsthm}
\usepackage{mathtools}
\usepackage{braket}
\usepackage{comment}
\usepackage{mathpazo}
\usepackage{bbm}
\usepackage{enumerate}
\usepackage{url}
\usepackage{hyperref}
\usepackage[dvipsnames]{xcolor}
\hypersetup{
    bookmarksnumbered=true, 
    unicode=false, 
    pdfstartview={FitH}, 
    pdftitle={}, 
    pdfauthor={}, 
    pdfsubject={}, 
    pdfcreator={}, 
    pdfproducer={}, 
    pdfkeywords={}, 
    pdfnewwindow=true, 
    colorlinks=true, 
    linkcolor=NavyBlue, 
    citecolor=NavyBlue, 
    filecolor=NavyBlue, 
    urlcolor=NavyBlue 
}

\DeclareMathOperator{\tr}{Tr}

\DeclareMathOperator{\id}{\mathrm{id}}

\DeclareMathOperator{\fidelity}{F}

\newcommand{\proj}[2]{|{#1}\rangle\langle{#2}|}
\allowdisplaybreaks[4]

\newcommand{\tD}{\widetilde{D}}
\newcommand{\tS}{\widetilde{S}}

\DeclareMathOperator{\supp}{supp}

\theoremstyle{plain}
\newtheorem{theorem}{Theorem}
\newtheorem{lemma}[theorem]{Lemma}
\newtheorem{corollary}[theorem]{Corollary}
\newtheorem{proposition}[theorem]{Proposition}
\theoremstyle{definition}
\newtheorem{definition}[theorem]{Definition}

\theoremstyle{remark}
\newtheorem{conjecture}{Conjecture}
\newtheorem{remark}[conjecture]{Remark}

\begin{document}

\author{Kohdai Kuroiwa}
\email{kkuroiwa@uwaterloo.ca}
\affiliation{Institute for Quantum Computing and Department of Combinatorics and Optimization, University of Waterloo, Ontario N2L 3G1, Canada}
\affiliation{Perimeter Institute for Theoretical Physics, Ontario N2L 2Y5, Canada}

\title{Strong converse for visible ensemble-source quantum state redistribution}

\begin{abstract}
Strong converse is a remarkable phenomenon in information theory: the accuracy of an information-processing task drops abruptly to zero once one attempts to operate beyond the threshold at which faithful execution is possible. 
In this work, we investigate the strong converse property for \textit{visible ensemble-source quantum state redistribution}. 
In this task, the sender attempts to transmit a quantum system to the receiver while maintaining correlations among quantum systems held by the sender, the receiver, and the referee, with the assistance of quantum and classical communication and shared entanglement between the sender and the receiver.
Conventional quantum state redistribution considers identical copies of a pure state. 
In ensemble-source quantum state redistribution, by contrast, the target states are drawn from a quantum ensemble, so the model covers more general scenarios. 
In particular, we focus on the \textit{visible} setting, in which the sender can use the classical label of the sampled state during encoding. 
Using a R{\'e}nyi-entropy approach, we establish the strong converse for the entire achievable rate region of visible ensemble-source quantum state redistribution.
Our results provide a new strong converse property in quantum information theory, and we believe the method may extend other information-processing tasks involving ensemble sources.

\end{abstract}
\maketitle

\section{Introduction}
\textit{Source coding} or the \textit{data compression} is one of the most fundamental tasks in communication theory as it establishes how efficiently information can be transmitted.
In this task, the sender draws data (samples) from a known distribution (source) independently and identically an asymptotically large number of times, 
encodes the drawn data to compress its size, and sends the compressed data to the receiver noiselessly. 
Then, the decoder applies a decoding operation to recover the original data. 
The size of the encoded data divided by the number of samples is called the \textit{compression rate}. 
The goal is to transmit the data from the sender to the receiver with vanishing error at the smallest possible compression rate. 
In Shannon's source coding theorem~\cite{Shannon1948}, the optimal compression rate is characterized by the \textit{entropy} of the distribution. 
Slepian and Wolf~\cite{Slepian1973} later extended this model to a correlated source, which can also be viewed as source coding with side information at the receiver.  

These concepts of source coding extend naturally to the quantum setting. 
Schumacher~\cite{Schumacher1995} pioneered quantum data compression for pure-state sources. 
Devetak and Winter~\cite{Devetak2003} subsequently introduced a quantum analog of Slepian-Wolf coding as the classical data compression with the receiver's quantum side information, which is referred to as \textit{classical-quantum Slepian-Wolf} task. 
The fully quantum version of Slepian-Wolf coding was investigated in Ref.~\cite{Abeyesinghe2006} for entangled sources. 
In the \textit{fully quantum Slepian-Wolf} protocol, the sender and the receiver initially shared many copies of correlated quantum states, and the sender aims to transmit their subsystem to the receiver with asymptotically vanishing error. 
Remarkably, the protocol also yields optimal protocols for several other information-processing tasks. 

Devetak and Yard unified these quantum source-coding scenarios as the \textit{quantum state redistribution} task~\cite{Devetak2008a, Yard2009}. 
In this task, the sender and the receiver each hold quantum systems, and the sender aims to transmit a part of their system to the receiver while preserving the correlation of the entire state, with the assistance of shared entanglement. 
In that work, the authors adopted the \textit{entangled source} model. 
Schumacher's original work on quantum data compression~\cite{Schumacher1995} introduced two notions of \textit{quantum source}: the \textit{ensemble source} and the \textit{entangled source}. 
In the ensemble source model, which is a natural quantum extension of the classical source, the sender draws pure states from a known quantum ensemble in an independent and identically distributed (i.i.d.) manner, and aims to compress the drawn states. 
On the other hand, the entangled source refers to the scenario in which the sender has many copies of a quantum state correlated with an inaccessible purifying reference system, and they aim to transmit their subsystem to the receiver while preserving the correlation with the reference.
The two models have the same optimal rate for unassisted pure-state compression, but this is not always the case in general. 
Indeed, they need not agree even in pure-state compression with entanglement assistance~\cite{Khanian2019a}. 
Motivated by this fact, Khanian and Winter introduced quantum state redistribution for ensemble sources~\cite{Khanian2020a, Khanian2021}. 
Subsequently, the most general ensemble-source state redistribution was characterized in Ref.~\cite{Wakakuwa2022} under the name of \textit{hybrid quantum state redistribution}, allowing both the sender and the receiver to use classical side information. 

In these quantum source-coding problems, the trade-off between the accuracy and rate of transmission has been of central interest as it reveals the fundamental performance of a communication task. 
In particular, \textit{strong converse} phenomena exhibit an extreme and discontinuous trade-off: the accuracy of the transmission approaches zero when the rate goes below the optimal rate. 
Strong converse in quantum Shannon theory was first discussed by Jozsa and Schumacher~\cite{Richard1994} for pure-state compression, and Winter~\cite{Winter1999} later completed the proof of the strong converse for this task.
For quantum state redistribution, Berta \textit{et al}. proved a strong converse theorem by characterizing one-shot rates~\cite{Berta2016} using the smooth-entropy framework introduced by Renner~\cite{Renner05}. 
Leditzky, Wilde, and Datta subsequently gave an alternative proof using quantum R{\'e}nyi entropies~\cite{Leditzky2016}, by extending the fidelity bound of Ref.~\cite{Hayden2002}. 
Recently, substantial progress has been reported on strong converse for mixed-state compression
~\cite{Khanian2022b}, 
and subsequently, an exponential strong converse for blind mixed-state compression was shown in Ref.~\cite{kuroiwa2026exponentialstrongconverseblind}. 
However, despite this progress, little has been understood about strong converse for ensemble-source quantum state redistribution, or more generally, hybrid quantum state redistribution. 

In this work, we study a visible scenario of ensemble-source quantum state redistribution we call \textit{visible state redistribution}, where the sender knows the classical label of the shared state. 
This model is a special case of the setting in Ref.~\cite{Wakakuwa2022}, whereas that work did not analyze this special case explicitly. 
Our setting also extends the model of Ref.~\cite{Khanian2020a,Khanian2021} by granting the sender access to the label. 
Unlike Refs.~\cite{Devetak2008a,Yard2009, Khanian2020a,Khanian2021}, in which the rate region for quantum communication and shared entanglement was investigated, we also take the classical communication rate into account. 
In fact, in the visible setting, one can outperform the naive strategy of sending the label classically and then applying the conventional quantum state redistribution protocol developed in Refs.~\cite{Devetak2008a,Yard2009}. 
An achievable rate region can be derived from results of Ref.~\cite{Wakakuwa2022}; here, we prove the strong converse for the full rate region involving all of quantum communication, classical communication, and net entanglement consumption. 
We use the R{\'e}nyi-entropy approach developed in Ref.~\cite{Leditzky2016}, together with the extended Uhlmann's theorem introduced in Ref.~\cite{Wakakuwa2022}, to derive fidelity bounds that decay exponentially whenever the rates lie outside the achievable region. 
Thus, for visible ensemble-source quantum state redistribution, the optimal rate region is a sharp performance threshold.

Our results shed new light on strong converse based on the R{\'e}nyi entropic approach by considering the newly developed setting of visible ensemble-source quantum state redistribution. 
The approach employed in this paper may also apply to other ensemble-source settings. 

The rest of the paper is organized as follows. 
In Sec.~\ref{sec:background}, we introduce our notation and review the relevant background. 
In Sec.~\ref{sec:visible_state_redistribution}, we formally define visible ensemble-source quantum state redistribution and introduce its purified representation.
In Sec.~\ref{sec:strong_converse}, we prove our main theorem of the strong converse for the visible state redistribution. 
In Sec.~\ref{sec:conclusion}, we conclude this work by summarizing our results and discussing future directions.

\section{Background}~\label{sec:background}
In this section, we introduce notation and review background materials.

\subsection{Notation}~\label{subsec:notation}
Throughout, we use capital letters $A,B,\ldots$ to represent quantum systems. 
For a quantum system $A$, we let $\mathcal{H}_A$ denote the corresponding complex Hilbert space. 
We only consider finite-dimensional systems in this paper. 
Given a quantum system $A$, we use $|A|$ to denote the dimension of the corresponding Hilbert space.
Given two quantum systems $A$ and $B$ with $|A| \leq |B|$, we write an isometry from $A$ to $B$ as $U^{A\to B}$. 
Whenever $A=B$, we abbreviate $A\to B$ by $A$ alone. 
For example, $I^A$ denotes the identity operator on $A$. 
Similarly, for systems $A$ and $B$, we write a quantum channel from $A$ to $B$, that is, a completely positive and trace-preserving (CPTP) linear map from square matrices on $\mathcal{H}_A$ to those on $\mathcal{H}_B$ as $\mathcal{N}^{A\to B}$. 
Its Stinespring dilation \cite{Stinespring1955} is written $U^{A\to BE}_{\mathcal{N}}$ with the environment system $E$.
Similar to the notation for operators, we only list the common space when the input and output spaces are the same. 
For example, $\id^A$ denotes the identity channel on $A$.

\subsection{Fidelity}~\label{subsec:fidelity}
The fidelity $F(\rho,\sigma)$ between quantum states $\rho$ and $\sigma$ is defined as 
\begin{equation*}
    \fidelity(\rho,\sigma) \coloneqq \tr\left(\sqrt{\sqrt{\sigma}\rho\sqrt{\sigma}}\right). 
\end{equation*}
The fidelity between two states is expressed by using appropriate purifications of the given states. 
\begin{lemma}[Uhlmann~\cite{Uhlmann1976}]~\label{lem:uhlmann}
Let $\rho^A$ and $\sigma^A$ be quantum states on a system $A$, and let $\ket{\sigma}^{AR}$ be a purification of $\sigma^A$ with a purifying system $R$. 
Then, there exists a purification $\ket{\rho}^{AR}$ of $\rho^A$ such that 
\begin{equation*}
    \fidelity(\rho^{A},\sigma^{A}) = \left|\braket{\rho|\sigma}^{AR}\right|.
\end{equation*}
\end{lemma}
\noindent Fidelity monotonically increases under quantum operations. 
\begin{lemma}[Monotonicity~\cite{NielsenChuang2010,Wilde2017,Watrous2018}]~\label{lem:monotone-fidelity}
Let $\rho^A$ and $\sigma^A$ be quantum states, and let $\mathcal{N}^{A\to B}$ be a quantum channel. 
Then, 
\begin{equation*}
    \fidelity(\rho^{A},\sigma^{A}) \leq   \fidelity(\mathcal{N}^{A\to B}(\rho^{A}),\mathcal{N}^{A\to B}(\sigma^{A})). 
\end{equation*}
\end{lemma}

\begin{remark}
    By monotonicity of fidelity, we have 
    \begin{equation*}
    \left|\braket{\rho|\sigma}^{AR}\right| 
    = \fidelity(\proj{\rho}{\rho}^{AR},\proj{\sigma}{\sigma}^{AR}) 
    \leq \fidelity(\rho^{A},\sigma^{A}). 
\end{equation*}
Thus, from Uhlmann's theorem, 
\begin{equation*}
    \fidelity(\rho^{A},\sigma^{A}) = \max_{\ket{\rho}^{AR}:\tr_{R}[\proj{\rho}{\rho}^{AR}] = \rho^A}  \left|\braket{\rho|\sigma}^{AR}\right|  
    \end{equation*}
    given some purification $\ket{\sigma}^{AR}$ of $\sigma^{A}$. 
\end{remark}

Using Uhlmann's theorem, we can show a similar claim for quantum ensembles, which is referred to as \textit{the extended Uhlmann's theorem} in Ref.~\cite{Wakakuwa2022}. 
We give the proof in Appendix~\ref{appendix:proof_extended_uhlmann} for completeness.  

\begin{lemma}[Extended Uhlmann's Theorem~\cite{Wakakuwa2022}]
\label{lem:extended_uhlmann}
    Let $\rho^{ABX}$ be a quantum-classical state defined as 
    \begin{equation*}
        \rho^{ABX} \coloneqq \sum_{x\in\Sigma} p_x \proj{\rho_x}{\rho_x}^{AB} \otimes \proj{x}{x}^{X}, 
    \end{equation*}
    with purification 
    \begin{equation*}
        \ket{\rho}^{ABXX'} \coloneqq \sum_{x\in\Sigma} \sqrt{p_x} \ket{\rho_x}^{AB}\ket{x}^{X}\ket{x}^{X'}. 
    \end{equation*}
    Let $U^{AB\to \hat{A}\hat{B}E}$ be an isometry. 
    Define 
    \begin{align*}
        \ket{\sigma}^{\hat{A}\hat{B}EXX'} &\coloneqq  \sum_{x\in\Sigma} \sqrt{p_x}\ket{\sigma_x}^{\hat{A}\hat{B}E}\ket{x}^{X}\ket{x}^{X'} \coloneqq \sum_{x\in\Sigma} \sqrt{p_x}\left(U^{AB\to \hat{A}\hat{B}E}\ket{\rho_x}^{AB}\right)\ket{x}^{X}\ket{x}^{X'}.  
    \end{align*}
Then, there exists a collection of pure states $\{\ket{\phi_x}^{E}\}_{x\in\Sigma}$ such that 
\begin{equation*}
    \fidelity(\rho^{ABX}, \sigma^{\hat{A}\hat{B}X}) = \fidelity(\proj{\tilde{\rho}}{\tilde{\rho}}^{ABEXX'}, \proj{\sigma}{\sigma}^{\hat{A}\hat{B}EXX'}) (= |\braket{\tilde{\rho}|\sigma}|)
\end{equation*}
with 
\begin{equation*}
    \ket{\tilde{\rho}}^{ABEXX'} \coloneqq \sum_{x\in\Sigma} \sqrt{p_x} \ket{\rho_x}^{AB}\ket{\phi_x}^{E}\ket{x}^{X}\ket{x}^{X'}. 
\end{equation*}
\end{lemma}

\subsection{Quantum entropies}~\label{subsec:entropy}
We review the definitions and properties of quantum entropies. See standard textbooks such as Refs.~\cite{NielsenChuang2010,Wilde2017,Watrous2018} for more details. 

For a quantum state $\rho^A$ on a system $A$, the von Neumann entropy of $\rho^A$ is defined as 
\begin{equation*}
    S(\rho^A) \coloneqq S(A)_{\rho} \coloneqq -\tr(\rho^A\log_2 \rho^A). 
\end{equation*}
The von Neumann entropy has a dimensional upper bound given by 
\begin{equation*}
    S(\rho^A) \leq \log_2 |A|.  
\end{equation*}
The von Neumann entropy of a quantum state can be expressed in terms of a purification. 
\begin{lemma}~\label{lem:entropy_pure}
Let $\rho^{AR}$ be a pure quantum state on a joint system $AR$. 
Then, 
\begin{equation*}
    S(A)_{\rho} = S(R)_{\rho}. 
\end{equation*}
\end{lemma}

For a quantum state $\rho^{AR}$ on a joint system $AR$, the conditional quantum entropy $S(A|R)_{\rho}$ and the quantum mutual information of $\rho^{AR}$ are defined as 
\begin{align}
    S(A|R)_{\rho} &\coloneqq S(AR)_{\rho} - S(R)_{\rho}, \\
    I(A:R)_{\rho} &\coloneqq S(A)_{\rho} + S(R)_{\rho} - S(AR)_{\rho},
\end{align}
respectively. 
For quantum states $\rho$ and $\sigma$, the quantum relative entropy $D(\rho\|\sigma)$ is defined as 
\begin{equation*}
    D(\rho\|\sigma) \coloneqq 
    \Bigg\{\begin{array}{ll}
        \tr(\rho\log_2\rho - \rho\log_2\sigma) & \supp\rho\subseteq\supp\sigma,\\
        \infty & \mathrm{otherwise}.
    \end{array}
\end{equation*}
\noindent The von Neumann entropy and the quantum conditional entropy can be expressed in terms of the relative entropy. 
\begin{lemma}~\label{lem:relative}
Let $\rho^{AB}$ be a quantum state on a joint system $AB$. 
Then, 
\begin{align*}
    S(A)_{\rho} &= - D(\rho^A\|I^A), \\ 
    S(A|B)_{\rho} &= - D(\rho^{AB}\|I^{A}\otimes \rho^{B}) = -\min_{\sigma^{B}} D(\rho^{AB}\|I^{A}\otimes \sigma^{B}), 
\end{align*}
where the minimum is taken over the set of quantum states on the system $B$. 
\end{lemma}

\subsection{Quantum R{\'e}nyi entropies}~\label{subsec:renyi_entropy}
Here, we review the definitions of the sandwiched R{\'e}nyi divergence and the quantum R{\'e}nyi entropy. 
\begin{definition}[\cite{Martin2013,Wilde2014}]~\label{def:renyi-entropies}
\begin{enumerate}[(a)]
\item Let $\alpha\in (0,\infty)\setminus \lbrace 1\rbrace$, and let $\rho,\sigma$ be quantum states. 
If $\supp\rho\subseteq\supp\sigma$ for $\alpha>1$ or $\rho\not\perp\sigma$ for $\alpha\in(0,1)$, the \emph{sandwiched R{\'e}nyi divergence of order $\alpha$} is defined as
\begin{align}
\label{eq:definition_renyi_divergence}
\tD_\alpha(\rho\|\sigma) &\coloneqq \frac{1}{\alpha-1}\log \left[(\tr\rho)^{-1} \tr\left\lbrace\left(\sigma^{(1-\alpha)/2\alpha} \rho \sigma^{(1-\alpha)/2\alpha} \right)^\alpha \right\rbrace \right]\\
&= \frac{2\alpha}{\alpha-1} \log \left\| \rho^{1/2}\sigma^{(1-\alpha)/2\alpha}\right\|_{2\alpha} - \frac{1}{\alpha-1}\log\tr\rho.
\end{align}
Otherwise, we set $\tD_\alpha(\rho\|\sigma)=\infty$.

\item For a quantum state $\rho$ and $\alpha\in(0,\infty)\setminus\lbrace 1\rbrace$, the \emph{quantum R{\'e}nyi entropy of order $\alpha$} is defined as 
\begin{align}
S_\alpha(\rho) &\coloneqq -\tD_\alpha(\rho\|I). 
\end{align}
We write $S_\alpha(A)_\rho \coloneqq S_\alpha(\rho^A)$ for $\rho^A$.

\item For quantum state $\rho_{AB}$ and $\alpha\in(0,\infty)\setminus\lbrace 1\rbrace$, the \emph{quantum conditional R{\'e}nyi entropy of order $\alpha$} is defined as
\begin{align}
\tS_\alpha(A|B)_\rho \coloneqq -\min_{\sigma_B} \tD_\alpha(\rho^{AB}\|I^A\otimes\sigma^B).
\end{align}
\end{enumerate}
\end{definition}
In the limit of $\alpha \to 1$, the sandwiched R{\'e}nyi divergence $\tilde{D}_{\alpha}$ continuously approaches to the quantum relative entropy $D$. 
Recalling Lemma~\ref{lem:relative}, we have the following limits of the quantum R{\'e}nyi entropy and the quantum conditional R{\'e}nyi entropy: 
\begin{align*}
    \lim_{\alpha \to 1} S_\alpha(\rho) &= S(\rho)\\
    \lim_{\alpha \to 1} \tS_\alpha(A|B)_{\rho} &= S(A|B)_{\rho}. 
\end{align*}
Hereafter, we set 
\begin{equation*}
    \widetilde{D}_{1}(\rho\|\sigma) \coloneqq D(\rho\|\sigma)
\end{equation*}
to continuously define these quantities for the whole region of $(0,\infty)$. 

We list several important properties of quantum R{\'e}nyi entropies. 
\noindent 
The quantum R{\'e}nyi entropy is bounded by the dimension.
\begin{lemma}[Dimension Bound of the quantum R{\'e}nyi entropy~\cite{Martin2013,Wilde2014}]~\label{lem:dimension_bound}
Let $\alpha\in[0,\infty)$.
For an arbitrary state $\rho^{A}$, we have
\begin{align*}
0 \leq S_\alpha(A)_\rho \leq \log_2|A|. 
\end{align*}
\end{lemma}

\noindent The quantum R{\'e}nyi entropy of a bipartite state can be bounded as in the following lemma.  
\begin{lemma}[Joint R{\'e}nyi Entropy Bound~\cite{Martin2013,Wilde2014}]~\label{lem:joint_bound}
Let $\alpha\in[0,\infty)$.
Let $\rho^{AB}$ be a bipartite state. 
Then, 
\begin{align*}
S_\alpha(A)_{\rho} - \log_2|B| \leq S_\alpha(AB)_\rho \leq  S_\alpha(A)_{\rho} + \log_2|B|. 
\end{align*}
\end{lemma}

\noindent The quantum R{\'e}nyi entropy is invariant under isometric operations. 
\begin{lemma}[Isometric Invariance of the quantum R{\'e}nyi entropy~\cite{Martin2013,Wilde2014}]~\label{lem:unitary_invariance}
Let $\alpha\in[0,\infty)$.
For an arbitrary state $\rho^{A}$ and an arbitrary isometry $U^{A\to B}$, we have
\begin{align*}
S_\alpha(A)_\rho =  S_\alpha(B)_{U\rho U^\dagger}. 
\end{align*}
\end{lemma}

\noindent Similarly, the quantum conditional R{\'e}nyi entropy is also invariant under local isometric operations. 
\begin{lemma}[Isometric Invariance of the quantum conditional R{\'e}nyi entropy]~\label{lem:unitary_invariance_conditional}
Let $\alpha\in[0,\infty)$.
For an arbitrary state $\rho^{AB}$ and arbitrary isometries $U^{A\to A'}$ and $V^{B\to B'}$, we have
\begin{align*}
\tS_\alpha(A|B)_\rho =  \tS_\alpha(A'|B')_{(U\otimes V)\rho (U\otimes V)^\dagger}. 
\end{align*}
\end{lemma}

\noindent The quantum R{\'e}nyi entropy gives a separability criterion for bipartite quantum states. 
\begin{lemma}[Separability Criterion~\cite{Terhal2002_detecting}]~\label{lem:sep_criterion}
Let $\alpha\in [1,2]$.
Let $\rho^{AB}$ be a separable state. Then, 
\begin{align*}
S_\alpha(AB)_\rho \geq \max\left\{ S_\alpha(A)_{\rho}, S_\alpha(B)_{\rho}\right\}. 
\end{align*}
\end{lemma}

\noindent The quantum conditional R{\'e}nyi entropy satisfies data-processing inequality as seen in the following lemma. 
\begin{lemma}[Data-Processing Inequality~\cite{Salman2013,Frank2013}]~\label{lem:data_processing}
Let $\mathcal{N}^{B\to C}$ be a quantum channel from system $B$ to system $C$, and for a bipartite state $\rho^{AB}$, define $\sigma^{AC}\coloneqq (\id^A\otimes\mathcal{N}^{B\to C})(\rho^{AB})$.
Let $\alpha \in [1/2,\infty)$. 
Then, 
\begin{align*}
\tS_\alpha(A|B)_\rho &\leq \tS_\alpha(A|C)_\sigma. 
\end{align*}
\end{lemma}

\noindent The following chain rule holds for the quantum conditional R{\'e}nyi entropy. 
\begin{lemma}[Chain rule~\cite{Martin2013}]~\label{lem:chain_rule}
Let $\alpha\in[0,\infty)$.
For an arbitrary tripartite state $\rho^{ABC}$, we have
\begin{align*}
\tS_\alpha(A|BC)_\rho &\geq \tS_\alpha(AC|B)_\rho - \log|C|. 
\end{align*}
\end{lemma}

\noindent Here, we recall the dimension bound applicable to the quantum conditional R{\'e}nyi entropy. 
\begin{lemma}[Dimension Bound of the quantum conditional R{\'e}nyi entropy~\cite{Leditzky2016}]~\label{lem:dimension_bound_conditional}
Let $\alpha\in[1/2,\infty)$.
For an arbitrary tripartite state $\rho^{ABC}$, we have
\begin{align*}
\tS_\alpha(A|BC)_\rho + 2\log|C| &\geq \tS_\alpha(A|B)_\rho. 
\end{align*}
In particular, for a quantum-classical state $\rho^{ABX} = \sum_{x} p_x \rho^{AB}_x \otimes \proj{x}{x}^X$, 
\begin{align*}
\tS_\alpha(A|BX)_\rho + \log|X| &\geq \tS_\alpha(A|B)_\rho. 
\end{align*}
\end{lemma}

\noindent When a conditioning system is decoupled from the other systems, the quantum conditional R{\'e}nyi entropy does not change if one eliminates the conditioning system.  
\begin{lemma}[Decoupling~\cite{Leditzky2016}]~\label{lem:decoupling} 
Let $\alpha \in [1/2,\infty)$.
For states $\rho_{AB}$ and $\sigma_C$, we have
\begin{align*}
\tS_\alpha(A|BC)_{\rho\otimes\sigma} &= \tS_\alpha(A|B)_\rho. 
\end{align*}
\end{lemma}

\noindent We give a useful expression for the quantum conditional R{\'e}nyi entropy conditioned on a classical system.  
\begin{lemma}[\cite{Martin2013}]\label{lem:expression_conditional}
Let 
\begin{equation*}
\rho^{ABX} = \sum_{x \in \Sigma} p_x \rho_x^{AB} \otimes \proj{x}{x}^X     
\end{equation*}
be a quantum-classical state. 
For $\alpha\in (0,1) \cup (1,\infty)$, 
\begin{equation*}
\tS_\alpha(A|BX)_\rho = \frac{\alpha}{1 - \alpha} \log_2\left[\sum_{x \in \Sigma} p_x 2^{\frac{1-\alpha}{\alpha}\tS_{\alpha}(A|B)_{\rho_x}} \right]. 
\end{equation*}
\end{lemma}

\noindent When conditioned on a copy of the classical system, the quantum conditional R{\'e}nyi entropy may be simplified in the following way. 
\begin{lemma}\label{lem:simplification_conditional}
Let 
\begin{equation}~\label{eq:source_two_label}
\rho^{ABXX'} = \sum_{x \in \Sigma} p_x \rho_x^{AB} \otimes \proj{x}{x}^X \otimes \proj{x}{x}^{X'}.    
\end{equation} 
For $\alpha > 0$, 
\begin{equation}~\label{eq:condition_same_label}
\tS_\alpha(AX|BX')_\rho = \tS_\alpha(A|BX)_\rho. 
\end{equation}
\end{lemma}

\begin{proof}
We first show Eq.~\eqref{eq:condition_same_label} for $\alpha = 1$, that is, 
\begin{equation*}
    S(AX|BX')_\rho = S(A|BX)_\rho. 
\end{equation*}
By the definition of $\rho$ in Eq.~\eqref{eq:source_two_label}, 
we have 
\begin{align*}
    S(ABXX')_\rho &= S(ABX)_\rho, \\ 
    S(BX')_\rho &= S(BX)_\rho. 
\end{align*}
By using these relations, 
\begin{align*}
    S(AX|BX')_\rho 
    = S(ABXX')_\rho - S(BX')_\rho 
    = S(ABX)_\rho - S(BX)_\rho 
    = S(A|BX)_\rho
\end{align*}
as desired. 

Now, we consider the case where $\alpha \in (0,1) \cup (1,\infty)$. 
First, by Lemma~\ref{lem:expression_conditional}, 
\begin{equation}~\label{eq:condition_same_label_calc}
\tS_\alpha(AX|BX')_\rho = \frac{\alpha}{1 - \alpha} \log_2\left[\sum_{x \in \Sigma} p_x2^{\frac{1-\alpha}{\alpha}\tS_{\alpha}(AX|B)_{\rho_x \otimes \proj{x}{x}}} \right]. 
\end{equation}
We will show 
\begin{equation}~\label{eq:conditional_entropy_pure_product}
    \tS_{\alpha}(AX|B)_{\rho_x \otimes \proj{x}{x}} = \tS_{\alpha}(A|B)_{\rho_x}. 
\end{equation}
First, we show the ``$\leq$'' direction. 
Let $\sigma^B$ denote the optimal state achieving $\tS_{\alpha}(AX|B)_{\rho_x \otimes \proj{x}{x}}$; that is, 
\begin{equation}~\label{eq:pure_product_optimal}
    \tS_\alpha(AX|B)_{\rho_x \otimes \proj{x}{x}} = - \tD_\alpha(\rho_x^{AB}\otimes \proj{x}{x}^X\|I^A\otimes\sigma^B\otimes I^X).
\end{equation}
Based on the definition in Eq.~\eqref{eq:definition_renyi_divergence}, 
\begin{align}
    &\tD_\alpha(\rho_x^{AB}\otimes \proj{x}{x}^X\|I^A\otimes\sigma^B\otimes I^X) \nonumber \\
    &= \frac{1}{\alpha-1}\log \left[\tr\left\lbrace\left(\left(I^A \otimes (\sigma^B)^{(1-\alpha)/2\alpha}\right) \rho_x^{AB} \left(I^A \otimes (\sigma^B)^{(1-\alpha)/2\alpha}\right) \right)^\alpha \otimes \proj{x}{x}^X \right\rbrace \right] \nonumber \\
    &= \frac{1}{\alpha-1}\log \left[\tr\left\lbrace\left(\left(I^A \otimes (\sigma^B)^{(1-\alpha)/2\alpha}\right) \rho_x^{AB} \left(I^A \otimes (\sigma^B)^{(1-\alpha)/2\alpha}\right) \right)^\alpha \right\rbrace \right] 
    \nonumber \\ 
    \label{eq:renyi_divergence_pure_product_calc1}
    &= \tD_\alpha(\rho_x^{AB}\|I^A\otimes\sigma^B). 
\end{align}
Thus, due to Eqs.~\eqref{eq:pure_product_optimal} and \eqref{eq:renyi_divergence_pure_product_calc1}, 
\begin{equation}~\label{eq:upper_bound_pure_product}
    \tS_\alpha(AX|B)_{\rho_x \otimes \proj{x}{x}} = - \tD_\alpha(\rho_x^{AB}\otimes \proj{x}{x}^X\|I^A\otimes\sigma^B\otimes I^X) = -\tD_\alpha(\rho_x^{AB}\|I^A\otimes\sigma^B) \leq \tS_\alpha(A|B)_{\rho_x}. 
\end{equation}

The opposite direction (``$\geq$'') can be shown similarly. 
Let $\sigma^B$ now denote the optimal state achieving $\tS_{\alpha}(A|B)_{\rho_x}$; that is, 
\begin{equation}~\label{eq:no_product_optimal}
    \tS_\alpha(A|B)_{\rho_x} = - \tD_\alpha(\rho_x^{AB}\|I^A\otimes\sigma^B).
\end{equation}
Based on the definition in Eq.~\eqref{eq:definition_renyi_divergence}, 
\begin{align}
    &\tD_\alpha(\rho_x^{AB}\otimes \proj{x}{x}^X\|I^A\otimes\sigma^B\otimes I^X) \nonumber \\
    &\geq \frac{1}{\alpha-1}\log \left[\tr\left\lbrace\left(\left(I^A \otimes (\sigma^B)^{(1-\alpha)/2\alpha}\right) \rho_x^{AB} \left(I^A \otimes (\sigma^B)^{(1-\alpha)/2\alpha}\right) \right)^\alpha \otimes \proj{x}{x}^X \right\rbrace \right] \nonumber \\
    &= \frac{1}{\alpha-1}\log \left[\tr\left\lbrace\left(\left(I^A \otimes (\sigma^B)^{(1-\alpha)/2\alpha}\right) \rho_x^{AB} \left(I^A \otimes (\sigma^B)^{(1-\alpha)/2\alpha}\right) \right)^\alpha \right\rbrace \right] 
    \nonumber \\ 
    \label{eq:renyi_divergence_pure_product_calc2}
    &= \tD_\alpha(\rho_x^{AB}\|I^A\otimes\sigma^B). 
\end{align}
Thus, due to Eqs.~\eqref{eq:no_product_optimal} and \eqref{eq:renyi_divergence_pure_product_calc2}, 
\begin{equation}~\label{eq:lower_bound_pure_product}
    \tS_\alpha(AX|B)_{\rho_x \otimes \proj{x}{x}} \geq - \tD_\alpha(\rho_x^{AB}\otimes \proj{x}{x}^X\|I^A\otimes\sigma^B\otimes I^X) = -\tD_\alpha(\rho_x^{AB}\|I^A\otimes\sigma^B) = \tS_\alpha(A|B)_{\rho_x}. 
\end{equation}
Due to Eqs.~\eqref{eq:upper_bound_pure_product} and~\eqref{eq:lower_bound_pure_product}, we have Eq.~\eqref{eq:conditional_entropy_pure_product} as desired. 
Thus, from Eqs.~\eqref{eq:condition_same_label_calc} and~\eqref{eq:conditional_entropy_pure_product}, it follows that 
\begin{align*}
    \tS_\alpha(AX|BX')_\rho 
    &= \frac{\alpha}{1 - \alpha} \log_2\left[\sum_{x \in \Sigma} p_x2^{\frac{1-\alpha}{\alpha}\tS_{\alpha}(AX|B)_{\rho_x \otimes \proj{x}{x}}} \right] \\ 
    &=\frac{\alpha}{1 - \alpha} \log_2\left[\sum_{x \in \Sigma} p_x2^{\frac{1-\alpha}{\alpha}\tS_{\alpha}(A|B)_{\rho_x}} \right] \\
    &= \tS_\alpha(A|BX')_\rho,  
\end{align*}
which shows Eq.~\eqref{eq:condition_same_label}.
\end{proof}

\noindent The quantum R{\'e}nyi entropy satisfies the following flagging inequality. 
\begin{lemma}[Flagging inequality]\label{lem:flagging}
    Let 
    \begin{equation}
    \rho^{AX} = \sum_{x \in \Sigma} p_x \rho_x^{A} \otimes \proj{x}{x}^X.    
    \end{equation} 
    For $\alpha > 0$, 
    \begin{equation}
    S_\alpha(A)_\rho \leq S_\alpha(AX)_\rho. 
    \end{equation}
\end{lemma}
\begin{proof}
Tracing out the classical register $X$ gives
\begin{equation*}
    \rho^A = \sum_{x\in\Sigma} p_x\rho_x^A.
\end{equation*}
Suppose first that $\alpha\neq 1$. By definition,
\begin{equation}
    S_\alpha(A)_\rho
    =
    \frac{1}{1-\alpha}
    \log
    \tr\left[
        \left(\sum_{x\in\Sigma}p_x\rho_x^A\right)^\alpha
    \right].
\end{equation}
Since the states in $\rho^{AX}$ are supported on mutually orthogonal
subspaces of the classical register, 
\begin{equation*}
    \left(\rho^{AX}\right)^\alpha
    =
    \sum_{x\in\Sigma}
    p_x^\alpha
    \left(\rho_x^A\right)^\alpha
    \otimes \proj{x}{x}^X.
\end{equation*}
Consequently,
\begin{equation*}
    S_\alpha(AX)_\rho
    =
    \frac{1}{1-\alpha}
    \log
    \left(
        \sum_{x\in\Sigma}
        p_x^\alpha
        \tr\left[(\rho_x^A)^\alpha\right]
    \right).
\end{equation*}
Set $P_x:=p_x\rho_x^A$. 
The trace-power inequality for positive semidefinite operators~\cite[Theorems~6.32--6.33]{HiaiPetz2014}, states that
\begin{equation*}
    \tr\left[\left(\sum_{x\in\Sigma}P_x\right)^\alpha\right]
    \begin{cases}
        \displaystyle
        \leq \sum_{x\in\Sigma}\tr[P_x^\alpha],
        & 0<\alpha<1,\\
        \displaystyle
        \geq \sum_{x\in\Sigma}\tr[P_x^\alpha],
        & \alpha>1.
    \end{cases}
\end{equation*}
Using
\begin{equation*}
    \sum_{x\in\Sigma}\tr[P_x^\alpha]
    =
    \sum_{x\in\Sigma}
    p_x^\alpha\tr\left[(\rho_x^A)^\alpha\right]
    =
    \tr\left[(\rho^{AX})^\alpha\right],
\end{equation*}
we obtain
\begin{equation}
    \tr\left[(\rho^A)^\alpha\right]
    \begin{cases}
        \leq \tr\left[(\rho^{AX})^\alpha\right],
        & 0<\alpha<1,\\
        \geq \tr\left[(\rho^{AX})^\alpha\right],
        & \alpha>1.
    \end{cases}
\end{equation}
For $0<\alpha<1$, the factor $(1-\alpha)^{-1}$ is positive,
whereas for $\alpha>1$ it is negative. Thus, in both cases,
\begin{equation*}
    S_\alpha(A)_\rho
    \leq
    S_\alpha(AX)_\rho.
\end{equation*}
Finally, the case $\alpha=1$ follows by continuity of the Rényi entropy at $\alpha=1$, where it reduces to the von Neumann entropy.
\end{proof}

\noindent Now, we review the key lemma to prove strong converse, which gives an upper bound on the fidelity using the quantum conditional R{\'e}nyi entropy. 
\begin{lemma}[Fidelity Bound~\cite{Leditzky2016}]\label{lem:fidelity_bound}
Let $\rho^{AB},\sigma^{AB}$ be quantum states, and for $\alpha\in(1/2,1)$ define $\beta \coloneqq \alpha/(2\alpha-1)$. Then, 
\begin{align*}
S_\alpha(A)_\rho - S_\beta(A)_\sigma &\geq \frac{2\alpha}{1-\alpha} \log_2 \fidelity(\rho_{A},\sigma_{A}),  \\
\tS_\alpha(A|B)_\rho - \tS_\beta(A|B)_\sigma &\geq \frac{2\alpha}{1-\alpha} \log_2 \fidelity(\rho_{AB},\sigma_{AB}). 
\end{align*}
\end{lemma}

\section{Visible ensemble-source quantum state redistribution}
\label{sec:visible_state_redistribution}
In this section, we introduce visible ensemble-source quantum state redistribution. 
In Sec.~\ref{subsec:setup}, we introduce the setup of this task, and in Sec.~\ref{subsec:purified}, we describe visible state redistribution with purifying systems. 

\subsection{Setting}
\label{subsec:setup}
In this section, we introduce the setup of visible ensemble-source quantum state redistribution. 
This scenario involves three parties: Alice (the sender), Bob (the receiver), and a referee holding the reference system. 
Let $\{p_x,\ket{\rho_x}^{ABCR}\}_{x\in\Sigma}$ be a quantum ensemble. 
A memoryless source state in \textit{ensemble-source quantum state redistribution} with side information has the form: 
\begin{equation*}
    \rho^{ABCRJX} \coloneqq \sum_{x \in \Sigma} p_x\proj{\rho_x}{\rho_x}^{ABCR} \otimes\proj{j_x}{j_x}^J \otimes \proj{x}{x}^X.
\end{equation*}
Here, $C$ is the target system to be transmitted, $A$ is Alice's system, $B$ is Bob's system, $R$ is the reference system (a purifying system of $ABC$), $J$ is Alice's side information, and $X$ is the referee's copy of the label. 
In this work, we focus on the visible scenario where the sender has a copy of the label as the side information, that is, $J=X$, and this setup is called \textit{visible state redistribution}. 
Note that when the side information is trivial, that is, $J = \emptyset$, the setup coincides with that of Ref.~\cite{Khanian2020a,Khanian2021} and is called \textit{blind state redistribution}. 

We now define a general entanglement-assisted visible state-redistribution protocol. 

\begin{enumerate}
    \setcounter{enumi}{-1}
    \item Before the protocol, Alice and Bob share a maximally entangled state $\Phi^{A_0B_0}$ where $|A_0| = |B_0|$. 
    
    \item The referee draws a state independently from this source $n$ times and obtains $(\rho^{\otimes n})^{A^nB^nC^nR^nJ^nX^n}$. 
        The referee then distributes the target system $C^n$, the system $A^n$, and the classical side information $J^n$ to Alice and the system $B^n$ to Bob while retaining the reference system $R^n$ and the label $X^n$.

    \item Alice applies an encoding operation $\mathcal{E}_n^{A^nC^nJ^nA_0 \to M^QM^C\hat{A}^nA_1}$ to her state and obtains the intermediate state 
        \begin{equation*}
            \xi_n^{M^QM^C\hat{A}^nB^nR^nB_0X^nA_1} \coloneqq \mathcal{E}_n^{A^nC^nJ^nA_0 \to M^QM^C\hat{A}^nA_1}\left(\rho^{\otimes n} \otimes \Phi\right), 
        \end{equation*}
        where $M^Q$ is a quantum message system and $M^C$ is a classical message system. In particular, $\xi_n^{M^C}$ is diagonal. 
        Then, Alice sends the system $M^Q$ through the noiseless quantum channel and $M^C$ through the noiseless classical channel. 

    \item Bob applies a decoding operation $\mathcal{D}_n^{MB^nB_0 \to \hat{B}^n\hat{C}^nB_1}$ to recover the original state, and gets the final state 
        \begin{equation*}
        \nu_n^{\hat{A}^n\hat{B}^n\hat{C}^nR^nX^nA_1B_1} \coloneqq \mathcal{D}_n^{M^QM^CB^nB_0 \to \hat{B}^n\hat{C}^nB_1}\left(\xi_n\right) = \mathcal{D}_n^{M^QM^CB^nB_0 \to \hat{B}^n\hat{C}^nB_1}\circ\mathcal{E}_n^{A^nC^nJ^nA_0 \to M^QM^C\hat{A}^nA_1}\left(\rho^{\otimes n} \otimes \Phi\right). 
        \end{equation*}
\end{enumerate}
Hence, during the task, the state evolves as follows: 
\begin{equation*}
    (\rho^{\otimes n})^{A^nB^nC^nR^nJ^nX^n}\otimes \Phi^{A_0B_0} \xrightarrow{\mathcal{E}_n} \xi_n^{M^QM^C\hat{A}^nB^nR^nB_0X^nA_1} \xrightarrow{\mathcal{D}_n} \nu_n^{\hat{A}^n\hat{B}^n\hat{C}^nR^nX^nA_1B_1}. 
\end{equation*}

The accuracy of the protocol is measured by the following fidelity: 
\begin{equation}
    \label{eq:fidelity_QSR}
    F_n \coloneqq \fidelity((\rho^{\otimes n})^{A^nB^nC^nR^nX^n}\otimes \Phi^{A_1B_1},\nu_n^{\hat{A}^n\hat{B}^n\hat{C}^nR^nX^nA_1B_1}).
\end{equation}
The qubit rate $Q_n$, classical-bit (cbit) rate $C_n$ and entanglement rate $E_n$ are defined as
\begin{align*}
    Q_n &= \frac{1}{n} \log_2 |M^Q|,\\
    C_n &= \frac{1}{n} \log_2 |M^C|,\\
    E_n &= \frac{1}{n} \left(\log_2|A_0| - \log_2|A_1|\right) = \frac{1}{n} \left(\log_2|B_0| - \log_2|B_1|\right), 
\end{align*}
respectively.

\begin{definition}
We say that a tuple $(q,c,e)$ of qubit rate $q$, cbit rate $c$ and entanglement rate $e$ is achievable 
if there exists a sequence $\{(\mathcal{E}_n,\mathcal{D}_n)\}_n$ 
such that
$Q_n \to q$, 
$C_n \to c$, 
$E_n \to e$,
and 
$F_n \to 1$. 
\end{definition}

By considering a special case in \cite[Theorem~4]{Wakakuwa2022}, we have the following achievable rate region. 
\begin{proposition}[Achievability]~\label{claim:QSR}
    For the visible ensemble-source quantum state redistribution with source $\rho^{ABCRJX}$, a rate tuple $(q,c,e)$ is achievable if 
    \begin{align}
    \label{eq:rate_region_qc_general}
    2q + c &\geq S(C|B)_{\rho} + S(C|AX)_{\rho}, \\ 
 \label{eq:rate_region_qce_general}
    q + c + e &\geq S(C|B)_{\rho}, \\ 
 \label{eq:rate_region_qe_general}
    q + e &\geq S(C|BX)_{\rho}.
    \end{align}
\end{proposition}
\begin{proof}
    Set $Y = Z = \emptyset$ in \cite[Theorem~4]{Wakakuwa2022}. 
    The bound on $2q+c$ is given by 
        \begin{equation}
            2q+c \geq \max\left\{S(C|B)_{\rho} + S(C|AX)_{\rho}, S(C|BX)_{\rho} + S(C|AX)_{\rho} \right\}. 
        \end{equation}
    Strong subadditivity of the von Neumann entropy (or data processing of the conditional quantum entropy) states that 
    \begin{equation*}
       S(C|B)_{\rho} \geq S(C|BX)_{\rho}. 
    \end{equation*}
    Thus, we have 
    \begin{equation}
        2q+c \geq S(C|B)_{\rho} + S(C|AX)_{\rho},
    \end{equation}
    which is Eq.~\eqref{eq:rate_region_qc_general}. 
    The remaining two inequalities~\eqref{eq:rate_region_qce_general} and \eqref{eq:rate_region_qe_general} are directly obtained from \cite[Theorem~4]{Wakakuwa2022}. 
\end{proof}

\begin{remark}
    In this visible scenario, a natural baseline protocol is: 
\begin{enumerate}
    \item Alice sends the label $x^n$ classically to Bob; 
    \item Alice and Bob perform the optimal quantum state redistribution protocol of Refs.~\cite{Devetak2008a,Yard2009} conditionally on the label $x^n$. 
\end{enumerate}
However, this protocol is not optimal in general; see Appendix~\ref{appendix:naive_protocol}. 
\end{remark}

\subsection{Visible state redistribution in a purified picture}
\label{subsec:purified}
In this section, we describe the visible state redistribution task in a purified picture. 
Let 
\begin{equation*}
    \ket{\rho}^{ABCRJXX'} \coloneqq \sum_{x \in \Sigma} \sqrt{p_x} \ket{\rho_x}^{ABCR} \ket{x}^{J} \ket{x}^{X} \ket{x}^{X'}
\end{equation*}
be a purification of the given state $\rho^{ABCRJX}$. 
We use Stinespring dilations of the encoding operation $\mathcal{E}_n$ and decoding operation $\mathcal{D}_n$. 
We keep copies $M^C_1$, $M^C_2$, and $M^C_3$ of the classical message system $M^C$, and define the Stinespring dilations $U_{\mathcal{E}_n}^{A^nC^nJ^nA_0 \to \hat{A}^nA_1M^QM^CM^C_1M^C_2W_1}$ and $U_{\mathcal{D}_n}^{B^nB_0M^QM^C \to \hat{B}^n\hat{C}^n B_1M^C_3W_2}$, 
where $W_1$ and $W_2$ are environment systems: 
\begin{align}
    U_{\mathcal{E}_n}^{A^nC^nJ^nA_0 \to \hat{A}^nA_1M^QM^CM^C_1M^C_2W_1} 
    &= \sum_{m} \ket{m}^{M^C}\ket{m}^{M^C_1}\ket{m}^{M^C_2} \otimes u_{m,\mathcal{E}_n}^{A^nC^nJ^nA_0 \to \hat{A}^nA_1M^QW_1} \\ 
    U_{\mathcal{D}_n}^{B^nB_0M^QM^C \to \hat{B}^n\hat{C}^nB_1 M^C_3W_2} 
    &= \sum_{m} \ket{m}^{M^C_3}\bra{m}^{M^C} \otimes u_{m,\mathcal{D}_n}^{B^nB_0M^Q \to \hat{B}^n\hat{C}^nB_1W_2}, 
\end{align}
where $u_{m,\mathcal{E}_n}^{A^nC^nJ^nA_0 \to \hat{A}^nA_1M^QW_1}$ satisfies 
\begin{equation*}
    \sum_{m} u_{m,\mathcal{E}_n}^\dagger u_{m,\mathcal{E}_n} = \mathbbm{1}^{A^nC^nJ^nA_0}
\end{equation*}
and $u_{m,\mathcal{D}_n}^{B^nB_0M^Q \to \hat{B}^n\hat{C}^nB_1W_2}$ satisfies 
\begin{equation*}
    u_{m,\mathcal{D}_n}^\dagger u_{m,\mathcal{D}_n} = \mathbbm{1}^{B^nB_0M^Q}
\end{equation*}
for all $m$. 
Therefore, the corresponding intermediate pure state is 
\begin{equation*}
    \begin{aligned}
        &\ket{\xi_n}^{\hat{A}^nB^nR^nA_1B_0M^QM^CM^C_1M^C_2W_1X^n{X'}^n} \\
        &\coloneqq U_{\mathcal{E}_n}^{A^nC^nJ^nA_0 \to \hat{A}^nA_1M^QM^CM^C_1M^C_2W_1}  \ket{\rho^{\otimes n}} \ket{\Phi}^{A_0B_0} \\ 
        &= \sum_{m} \ket{m}^{M^C}\ket{m}^{M^C_1}\ket{m}^{M^C_2} \left(u_{m,\mathcal{E}_n}^{A^nC^nJ^nA_0 \to \hat{A}^nA_1M^QW_1} \ket{\rho^{\otimes n}}^{A^nB^nC^nR^nJ^nX^n{X'}^{n}} \ket{\Phi}^{A_0B_0}\right)
    \end{aligned}
\end{equation*}
and the purified version of the resulting state is 
\begin{equation*}
    \begin{aligned}
        &\ket{\nu_n}^{\hat{A}^n\hat{B}^n\hat{C}^nR^nA_1B_1W_1W_2M^C_1M^C_2M^C_3X^n{X'}^n} \\
        &\coloneqq U_{\mathcal{D}_n}^{B^nB_0M^QM^C \to \hat{B}^n\hat{C}^nB_1 M^C_3W_2} \ket{\xi_n}^{\hat{A}^nB^nC^nR^nA_1B_0M^QM^CM^C_1M^C_2W_1X^n{X'}^n}  \\ 
        &= \sum_{m} \ket{m}^{M^C_1}\ket{m}^{M^C_2} \ket{m}^{M^C_3} \left(u_{m,\mathcal{D}_n}^{B^nB_0M^Q \to \hat{B}^n\hat{C}^nB_1W_2} u_{m,\mathcal{E}_n}^{A^nC^nJ^nA_0 \to \hat{A}^nA_1M^QW_1} \ket{\rho^{\otimes n}}^{A^nB^nC^nR^nJ^nX^n{X'}^{n}} \ket{\Phi}^{A_0B_0}\right). 
    \end{aligned}
\end{equation*}
Note that these states are classically coherent over copies of $M^C$. 

Apply the extended Uhlmann's theorem (Lemma~\ref{lem:extended_uhlmann}) to the final and target state. 
Then, there exists a collection of pure states $\{\ket{\phi_{x^n}}^{W_1W_2M^C_1M^C_2M^C_3}\}_{x^n\in\Sigma^n}$ such that 
\begin{equation*}
     \fidelity(\proj{\tilde{\rho}_n}{\tilde{\rho}_n}^{A^nB^nC^nR^nA_1B_1W_1W_2M^C_1M^C_2M^C_3X^n{X'}^n}, \proj{\nu_n}{\nu_n}^{\hat{A}^n\hat{B}^n\hat{C}^nR^nA_1B_1W_1W_2M^C_1M^C_2M^C_3X^n{X'}^n}) = F_n 
\end{equation*}
where 
\begin{equation}
   \label{eq:ext_uhlmann_rho} 
   \ket{\tilde{\rho}_n}^{A^nB^nC^nR^nA_1B_1W_1W_2M^C_1M^C_2M^C_3X^n{X'}^n} \coloneqq \sum_{x^n\in\Sigma^n} \sqrt{p_{x^n}} \ket{\rho_{x^n}}^{A^nB^nC^nR^n}\ket{\Phi}^{A_1B_1}\ket{\phi_{x^n}}^{W_1W_2M^C_1M^C_2M^C_3}\ket{x^n}^{X^n}\ket{x^n}^{{X'}^n}.  
\end{equation}
The proof of the extended Uhlmann's theorem shows that 
\begin{equation*}
    \ket{\phi_{x^n}}^{W_1W_2M^C_1M^C_2M^C_3} = \sum_{m} \sqrt{q_{m|x^n}} \ket{m}^{M^C_1}\ket{m}^{M^C_2}\ket{m}^{M^C_3} \ket{\phi'_{m,x^n}}^{W_1W_2}
\end{equation*}
for a conditional probability distribution $q_{m|x^n}$ and a family of pure state $\ket{\phi'_{m,x^n}}^{W_1W_2}$. 
See Appendix~\ref{appendix:proof_extended_uhlmann} and \cite[Lemma 31]{Wakakuwa2022}. 

\section{Strong converse for visible state redistribution}
\label{sec:strong_converse}
In this section, we prove strong converse of the achievable rate region in Proposition~\ref{claim:QSR} for the visible state redistribution. 
We use notation introduced in Sec.~\ref{sec:visible_state_redistribution}. 

The following theorem is the key to the strong converse, which gives upper bounds on the fidelity using R{\'e}nyi entropic quantities. 
\begin{theorem}[Main theorem]~\label{thm:fidelity_bound}
Let $\alpha \in \left(\tfrac{1}{2},1\right)$ and $\beta = \tfrac{\alpha}{2\alpha - 1}$. 
Then, for any visible ensemble-source state redistribution protocol described in the previous section, 
it holds that 
\begin{equation}~\label{eq:qc_bound}
    \log_2 F_n \leq \dfrac{1-\alpha}{2\alpha} n\left(2Q_n + C_n - \tS_{\beta}(RX|B)_{\rho} + \tS_{\alpha}(RX|CB)_{\rho}\right), 
\end{equation}
for $\alpha \in \left(\tfrac{1}{2},1\right)$ and $\beta = \tfrac{\alpha}{2\alpha - 1}$; 
\begin{equation}~\label{eq:qce_bound}
    \log_2 F_n \leq \dfrac{1-\alpha}{2\alpha} n\left(Q_n + C_n +E_n - S_{\beta}(CB)_{\rho} + S_{\alpha}(B)_{\rho}\right), 
\end{equation}
for $\alpha \in [\tfrac{2}{3},1)$ and $\beta = \tfrac{\alpha}{2\alpha - 1}$;
\begin{equation}~\label{eq:qe_bound}
    \log_2 F_n \leq \dfrac{1-\alpha}{2\alpha} n\left(Q_n + E_n - \tS_{\beta}(BC|X)_{\rho} + \tS_{\alpha}(B|X)_{\rho}\right). 
\end{equation} 
\end{theorem} 

Before proving Theorem~\ref{thm:fidelity_bound}, 
we first derive the strong converse from this theorem.

\begin{corollary}[Strong converse of visible state redistribution]~\label{cor:strong_converse}
Suppose that a visible state redistribution protocol yields the qubit rate $q$, the cbit rate $c$, and the entanglement rate $e$ outside of the rate region given in Proposition~\ref{claim:QSR}; that is, at least one of $2q + c < S(C|B)_{\rho} + S(C|AX)_{\rho}$, $q + c + e < S(C|B)_{\rho}$, and $q + e < S(C|BX)_{\rho}$ is satisfied. 
Then, there exists a constant $K>0$ such that 
    \begin{equation}~\label{eq:fidelity_exponential_decay}
        F_n \leq 2^{-Kn}
    \end{equation}
    for all sufficiently large $n$. 
\end{corollary}

\begin{proof}
Let $\epsilon_1, \epsilon_2, \epsilon_3 > 0$ be positive numbers to be fixed later. 
Since the given protocol achieves the qubit rate $q$ and the cbit rate $c$, 
there exists a positive integer $n_0$ such that 
\begin{align}
    \left|Q_n - q\right| &\leq \epsilon_1, \\ 
    \left|C_n - c\right| &\leq \epsilon_2, \\
    \left|E_n - e\right| &\leq \epsilon_3
\end{align}
for all $n \geq n_0$. 

First, 
suppose that $2q + c < S(C|B)_{\rho} + S(C|AX)_{\rho}$, 
and define  
\begin{equation}~\label{eq:rate_delta_1}
    \delta_1 \coloneqq S(C|B)_{\rho} + S(C|AX)_{\rho} - (2q+c) > 0. 
\end{equation}
Choose $\epsilon_1$ and $\epsilon_2$ such that $2\epsilon_1 + \epsilon_2 <\delta_1$. 
Eq.~\eqref{eq:qc_bound} in Theorem~\ref{thm:fidelity_bound} gives 
\begin{equation}~\label{eq:fidelity_bound_1}
    \log_2 F_n \leq \dfrac{1-\alpha}{2\alpha} n\left(2q + c + 2\epsilon_1 + \epsilon_2 - \tS_{\beta}(RX|B)_{\rho} + \tS_{\alpha}(RX|CB)_{\rho}\right) 
\end{equation}
for any $\alpha \in \left(\tfrac{1}{2},1\right)$ and $\beta = \tfrac{\alpha}{2\alpha - 1}$. 
Now set 
\begin{align*}
    r_1(\alpha) &\coloneqq  \tS_{\beta}(RX|B)_{\rho} - \tS_{\alpha}(RX|CB)_{\rho}, \\ 
    \kappa(\alpha) &\coloneqq \tfrac{1-\alpha}{2\alpha} > 0. 
\end{align*}
Then, Eq.~\eqref{eq:fidelity_bound_1} is rewritten as 
\begin{equation}~\label{eq:fidelity_bound_2}
    F_n \leq 2^{-n\kappa(\alpha)(r_1(\alpha) - (2q + c) - (2\epsilon_1 + \epsilon_2))}. 
\end{equation}
As $\alpha \to 1^-$, and hence $\beta \to 1^+$, 
we have  
    \begin{align*}
        \lim_{\alpha \to 1^-}r_1(\alpha)
        &=S(RX|B)_{\rho} - S(RX|CB)_{\rho} \\ 
        &= S(BRX)_{\rho} - S(B)_{\rho} - S(BCRX)_{\rho} + S(BC)_{\rho} \\ 
        &= S(C|B)_{\rho} + S(ACX')_{\rho} - S(AX')_{\rho} \\ 
        &= S(C|B)_{\rho} + S(C|AX)_{\rho}, 
    \end{align*}
    where the last equality follows from Lemma~\ref{lem:simplification_conditional}. 
Hence, due to the continuity of the R{\' e}nyi entropies, 
there exists $\alpha^* \in (1/2,1)$ such that $S(C|B)_{\rho} + S(C|AX)_{\rho} - r_1(\alpha^\prime) < \delta_1 - (2\epsilon_1 + \epsilon_2) $ for any $\alpha^\prime \in [\alpha^*,1)$. 
That is, $r_1(\alpha') -  (2q + c) - (2\epsilon_1 + \epsilon_2) > 0$ for $\alpha^\prime \in [\alpha^*,1)$. 
Choose one such $\alpha^\prime \in [\alpha^*,1)$, and define 
\begin{equation}~\label{eq:K_definition_1}
    K \coloneqq \kappa(\alpha^\prime)(r_1(\alpha^\prime) - (2q + c) - (2\epsilon_1 + \epsilon_2)) > 0. 
\end{equation}
Hence, due to Eqs.~\eqref{eq:fidelity_bound_2} and~\eqref{eq:K_definition_1}, we have the desired bound 
\begin{equation*}
    F_n \leq 2^{-Kn}.
\end{equation*}

The remaining cases are analogous, but here we show them explicitly. 
Define 
\begin{align*}
    r_2(\alpha) &\coloneqq S_{\beta}(CB)_{\rho} - S_{\alpha}(B)_{\rho}, \\ 
    r_3(\alpha) &\coloneqq \tS_{\beta}(BC|X)_{\rho} - \tS_{\alpha}(B|X)_{\rho}. 
\end{align*}
Continuity gives 
\begin{align*}
    \lim_{\alpha \to 1^-}r_2(\alpha) &= S(C|B)_{\rho}, \\
    \lim_{\alpha \to 1^-}r_3(\alpha) &= S(C|BX)_{\rho}.
\end{align*}
If $q+c+e<S(C|B)_{\rho}$, let $\delta_2 \coloneqq S(C|B)_{\rho} - (q+c+e) > 0$ and choose $\epsilon_1 + \epsilon_2 + \epsilon_3 < \delta_2$. 
Then, Eq.~\eqref{eq:qce_bound} yields 
\begin{equation*}
    2^{-n\kappa(\alpha)(r_2(\alpha) - (q + c + e) - (\epsilon_1 + \epsilon_2 + \epsilon_3))}. 
\end{equation*}
Choose $\alpha \in [\tfrac{2}{3}, 1)$ sufficiently close to one so that 
\begin{equation*}
    K \coloneqq \kappa(\alpha^\prime)(r_2(\alpha^\prime) - (q + c + e) - (\epsilon_1 + \epsilon_2 + \epsilon_3)) > 0, 
\end{equation*}
and we have $F_n \leq 2^{-nK}$. 
Similarly, if $q+e < S(C|BX)_{\rho}$, set $\delta_3 \coloneqq S(C|BX)_{\rho} - (q+e) > 0$ and choose $\epsilon_1 + \epsilon_3 < \delta_3$. 
From Eq.~\eqref{eq:qe_bound}, we have  
\begin{equation*}
    2^{-n\kappa(\alpha)(r_3(\alpha) - (q + e) - (\epsilon_1 + \epsilon_3))}, 
\end{equation*}
and by choosing $\alpha \in (\tfrac{1}{2}, 1)$ sufficiently close to one so that 
\begin{equation*}
    K \coloneqq \kappa(\alpha^\prime)(r_3(\alpha^\prime) - (q + e) - (\epsilon_1 + \epsilon_3)) > 0, 
\end{equation*}
we have $F_n \leq 2^{-nK}$. 
\end{proof}

Now, we give the proof of Theorem~\ref{thm:fidelity_bound}. 
In the proof, we repeatedly employ the properties of the R{\'e}nyi entropies given in Sec.~\ref{subsec:renyi_entropy}, and the extended Uhlmann's theorem (Lemma~\ref{lem:extended_uhlmann}) plays the key role. 
\begin{proof}[Proof of Theorem~\ref{thm:fidelity_bound}]
We first show Eq.~\eqref{eq:qc_bound}. 
Using Lemma~\ref{lem:fidelity_bound}, we have 
\begin{equation}~\label{eq:strong_converse_1}
     \dfrac{2\alpha}{1-\alpha}\log_2 F_n \leq  \tS_{\alpha}(R^nX^n|C^nB^n)_{\rho^{\otimes n}} - \tS_{\beta}(R^nX^n|\hat{C}^n\hat{B}^n)_{\nu_n}
\end{equation}
for $\alpha \in \left(\tfrac{1}{2},1\right)$ and $\beta = \tfrac{\alpha}{2\alpha - 1}$. 
Since the quantum conditional R{\'e}nyi entropy is additive for product states, 
\begin{equation}~\label{eq:strong_converse_2}
    \tS_{\alpha}(R^nX^n|C^nB^n)_{\rho^{\otimes n}} = n\tS_{\alpha}(RX|CB)_{\rho}. 
\end{equation}
Now, we evaluate the term of $- \tS_{\beta}(R^nX^n|\hat{C}^n\hat{B}^n)_{\nu_n}$. 
From the data-processing inequality (Lemma~\ref{lem:data_processing}), 
\begin{equation}
    \label{eq:qc_data_processing}
    - \tS_{\beta}(R^nX^n|\hat{C}^n\hat{B}^n)_{\nu_n}\leq  - \tS_{\beta}(R^nX^n|M^QM^CB_0B^n)_{\xi_n}. 
\end{equation}
By applying the dimension bound (Lemma~\ref{lem:dimension_bound_conditional}), 
\begin{equation}
\label{eq:qc_dimension_bound}
    - \tS_{\beta}(R^nX^n|M^QM^CB_0B^n)_{\xi_n} \leq 2\log_{2}|M^Q| + \log_2|M^C| - \tS_{\beta}(R^nX^n|B_0B^n)_{\xi_n}. 
\end{equation}
Since the marginal state $\xi_n^{B_0B^nR^nX^n}$ is in a tensor-product form between $B_0$ and $B^nR^nX^n$ (Lemma~\ref{lem:decoupling}), 
\begin{equation}
    \label{eq:tensor_product}
    \tS_{\beta}(R^nX^n|B_0B^n)_{\xi_n} = \tS_{\beta}(R^nX^n|B^n)_{\xi_n}. 
\end{equation}
Moreover, since the marginal states $\xi_n^{B^nR^nX^n}$ and $(\rho^{\otimes n})^{B^nR^nX^n}$ are the same, 
\begin{equation}
    \label{eq:qc_marginal_same}
    \tS_{\beta}(R^nX^n|B^n)_{\xi_n} = \tS_{\beta}(R^nX^n|B^n)_{\rho^{\otimes n}} = n\tS_{\beta}(RX|B)_{\rho}. 
\end{equation}
Combining Eqs.~\eqref{eq:qc_data_processing}-\eqref{eq:qc_marginal_same}, 
\begin{equation}
\label{eq:strong_converse_3}
     - \tS_{\beta}(R^nX^n|\hat{C}^n\hat{B}^n)_{\nu_n}\leq 2\log_{2}|M^Q| + \log_2|M^C| - n\tS_{\beta}(RX|B)_{\rho}. 
\end{equation}
From Eqs.~\eqref{eq:strong_converse_1}, \eqref{eq:strong_converse_2}, and \eqref{eq:strong_converse_3}, we have Eq.~\eqref{eq:qc_bound}.

Next, we prove Eq.~\eqref{eq:qce_bound}. 
We consider the state $\ket{\tilde{\rho}_n}^{A^nB^nC^nR^nA_1B_1W_1W_2M^C_1M^C_2M^C_3X^n{X'}^n}$ defined in Eq.~\eqref{eq:ext_uhlmann_rho} obtained by the extended Uhlmann's theorem (Lemma~\ref{lem:extended_uhlmann}). 
We have 
\begin{equation*}
    F_n = \fidelity\left(\proj{\tilde{\rho}_n}{\tilde{\rho}_n}^{A^nB^nC^nR^nA_1B_1W_1W_2M^C_1M^C_2M^C_3X^nX'^n}, \proj{\nu_n}{\nu_n}^{\hat{A}^n\hat{B}^n\hat{C}^nR^nA_1B_1W_1W_2M^C_1M^C_2M^C_3X^nX'^n}\right), 
\end{equation*}
and  
\begin{equation*}
\tr_{W_1W_2M^C_1M^C_2M^C_3X'^n}\left[\proj{\tilde{\rho}_n}{\tilde{\rho}_n}^{A^nB^nC^nR^nA_1B_1W_1W_2M^C_1M^C_2M^C_3X^nX'^n}\right] = (\rho^{\otimes n})^{A^nB^nC^nR^nX^n} \otimes \Phi^{A_1B_1}. 
\end{equation*}
Therefore, by Lemma~\ref{lem:fidelity_bound}, 
\begin{equation}~\label{eq:strong_converse_5}
\begin{aligned}
    \dfrac{2\alpha}{1-\alpha}\log_2 F_n 
    &\leq S_{\alpha}(\hat{B}^n\hat{C}^nB_1W_2)_{\nu_n} - S_{\beta}(B^nC^nB_1W_2)_{\tilde{\rho}_n}
\end{aligned}
\end{equation}
for $\alpha \in \left(\tfrac{1}{2},1\right)$ and $\beta = \tfrac{\alpha}{2\alpha - 1}$. 
By isometry invariance (Lemma~\ref{lem:unitary_invariance}), the flagging inequality (Lemma~\ref{lem:flagging}), and the dimension bound (Lemma~\ref{lem:joint_bound}) of the quantum R{\'e}nyi entropy, 
we have 
\begin{equation}~\label{eq:strong_converse_4}
\begin{aligned}
     S_{\alpha}(\hat{B}^n\hat{C}^nB_1W_2)_{\nu_n} 
     &\leq S_{\alpha}(\hat{B}^n\hat{C}^nB_1W_2M_3^C)_{\nu_n} \\
     &= S_{\alpha}(M^QM^CB_0B^n)_{\xi_n} \\
     &\leq \log_2|M^Q| + \log_2|M^C| + \log_2|B_0| + S_{\alpha}(B^n)_{\xi_n} \\
     &=  \log_2|M^Q| + \log_2|M^C| + \log_2|B_0| + nS_{\alpha}(B)_{\rho}.
\end{aligned} 
\end{equation}
On the other hand, looking at Eq.~\eqref{eq:ext_uhlmann_rho}, we have 
\begin{equation*}
    \tilde{\rho}_n^{B^nC^nB_1W_2} = \pi^{B_1}\otimes \sum_{x^n \in \Sigma^n} p_{x^n} \rho_{x^n}^{B^nC^n} \otimes \phi_{x^n}^{W_2}. 
\end{equation*}
This is a separable state by definition with respect to the partition $B^nC^n|W_2$. 
Hence, by Lemma~\ref{lem:sep_criterion}, when $\beta \in (1,2]$, we have 
\begin{equation}
    S_{\beta}(B^nC^nB_1W_2)_{\tilde{\rho}_n}  = \log_2|B_1| + S_{\beta}(B^nC^nW_2)_{\tilde{\rho}_n} \geq \log_2|B_1| + S_{\beta}(B^nC^n)_{\tilde{\rho}_n}. 
\end{equation}
The marginal states $\tilde{\rho}_n^{B^nC^n}$ and $(\rho^{\otimes n})^{B^nC^n}$ are the same, and hence 
\begin{equation}
    S_{\beta}(B^nC^n)_{\tilde{\rho}_n} = S_{\beta}(B^nC^n)_{\rho^{\otimes n}} = nS_{\beta}(BC)_{\rho}. 
\end{equation}
Consequently, 
\begin{equation}~\label{eq:strong_converse_6}
   S_{\beta}(B^nC^nW_2)_{\tilde{\rho}_n} \geq nS_{\beta}(BC)_{\rho}. 
\end{equation}
Combining Eqs.~\eqref{eq:strong_converse_4}-\eqref{eq:strong_converse_6}, when $\alpha \in \left(\tfrac{1}{2},1\right)$ and $\beta \in (1,2]$, we have 
\begin{equation*}
     \dfrac{2\alpha}{1-\alpha}\log_2 F_n 
   \leq \log_2|M^Q| + \log_2|M^C| + \log_2|B_0| - \log_2|B_1| + nS_{\alpha}(B)_{\rho} - nS_{\beta}(BC)_{\rho}, 
\end{equation*}
which is equivalent to Eq.~\eqref{eq:qce_bound} for $\alpha \in \left[\tfrac{2}{3},1\right)$. 

Finally, we prove Eq.~\eqref{eq:qe_bound}. 
From Eq.~\eqref{eq:ext_uhlmann_rho}, we obtain 
\begin{equation*}
     \tilde{\rho}_n^{B^nC^nB_1W_2M^C_1X^n} = \pi^{B_1} \otimes \sum_{x^n \in \Sigma^n}\sum_{m} p_{x^n}q_{m|x^n} \rho_{x^n}^{B^nC^n} \otimes {\phi'}_{m,x^n}^{W_2} \otimes \proj{m}{m}^{M^C_1} \otimes \proj{x^n}{x^n}^{X^n}. 
\end{equation*}
By Lemma~\ref{lem:fidelity_bound}, 
\begin{equation}~\label{eq:strong_converse_7}
\begin{aligned}
    \dfrac{2\alpha}{1-\alpha}\log_2 F_n  
    &\leq \tS_{\alpha}(\hat{B}^n\hat{C}^nB_1W_2|M^C_1X^n)_{\nu_n} - \tS_{\beta}(B^nC^nB_1W_2|M^C_1X^n)_{\tilde{\rho}_n}
\end{aligned}
\end{equation}
for $\alpha \in \left(\tfrac{1}{2},1\right)$ and $\beta = \tfrac{\alpha}{2\alpha - 1}$. 
We first evaluate $\tS_{\alpha}(\hat{B}^n\hat{C}^nB_1W_2|M^C_1X^n)_{\nu_n}$. 
By using Lemma~\ref{lem:simplification_conditional},  
\begin{equation}
    \label{eq:simplification_nu}
    \tS_{\alpha}(\hat{B}^n\hat{C}^nB_1W_2|M^C_1X^n)_{\nu_n} =  \tS_{\alpha}(\hat{B}^n\hat{C}^nB_1W_2M^C_3|M^C_1X^n)_{\nu_n}. 
\end{equation}
By isometry invariance of the quantum conditional R{\'e}nyi entropy (Lemma~\ref{lem:unitary_invariance_conditional}), 
\begin{equation}~\label{eq:strong_converse_8}
     \tS_{\alpha}(\hat{B}^n\hat{C}^nW_2M^C_3|M^C_1X^n)_{\nu_n}
     = \tS_{\alpha}(B^nB_0M^QM^C|M^C_1X^n)_{\xi_n}. 
\end{equation}
By using Lemma~\ref{lem:simplification_conditional} again, 
\begin{equation}
    \tS_{\alpha}(B^nB_0M^QM^C|M^C_1X^n)_{\xi_n} = \tS_{\alpha}(B^nB_0M^Q|M^C_1X^n)_{\xi_n}. 
\end{equation}
By the data-processing inequality (Lemma~\ref{lem:data_processing}), 
\begin{equation}
    \tS_{\alpha}(B^nB_0M^Q|M^C_1X^n)_{\xi_n} \leq \tS_{\alpha}(B^nB_0M^Q|X^n)_{\xi_n}. 
\end{equation}
By the dimension bound (Lemma~\ref{lem:dimension_bound_conditional}), 
\begin{equation}
    \label{eq:strong_converse_9}
    \tS_{\alpha}(B^nB_0M^Q|X^n)_{\xi_n} \leq \log_2|M^Q| + \log_2|B_0| + \tS_{\alpha}(B^n|X^n)_{\xi_n}
\end{equation}
Since the marginal states $\xi_n^{B^nX^n}$ and $(\rho^{\otimes n})^{B^nX^n}$ are the same, 
\begin{equation}
    \label{eq:strong_converse_10}
    \tS_{\alpha}(B^n|X^n)_{\xi_n} = \tS_{\alpha}(B^n|X^n)_{\rho^{\otimes n}} = n\tS_{\alpha}(B|X)_{\rho}. 
\end{equation}
From Eqs.~\eqref{eq:simplification_nu}-\eqref{eq:strong_converse_10}, it follows that 
\begin{equation}
    \label{eq:strong_converse_11}
    \tS_{\alpha}(\hat{B}^n\hat{C}^nB_1W_2|M^C_1X^n)_{\nu_n} \leq \log_2|M^Q| + \log_2|B_0| + n\tS_{\alpha}(B|X)_{\rho}. 
\end{equation}
On the other hand, by using the expression of the quantum conditional R{\'e}nyi entropy conditioned on a classical system (Lemma~\ref{lem:expression_conditional}), 
\begin{equation}
    \label{eq:strong_converse_12}
    \begin{aligned}
        \tS_{\beta}(B^nC^nB_1W_2|M^C_1X^n)_{\tilde{\rho}_n} 
        &= \log_2|B_1| + \frac{\beta}{1-\beta} \log_2\left[\sum_{x^n \in \Sigma^n}\sum_{m} p_{x^n}q_{m|x^n} 2^{\frac{1-\beta}{\beta}S_{\beta}(\rho_{x^n}^{B^nC^n} \otimes {\phi'}_{m,x^n}^{W_2}) } \right] \\ 
        &= \log_2|B_1| + \frac{\beta}{1-\beta} \log_2\left[\sum_{x^n \in \Sigma^n}\sum_{m} p_{x^n}q_{m|x^n} 2^{\frac{1-\beta}{\beta}\left(S_{\beta}(\rho_{x^n}^{B^nC^n}) + S_{\beta}({\phi'}_{m,x^n}^{W_2})\right) } \right] \\ 
        &\geq \log_2|B_1| + \frac{\beta}{1-\beta} \log_2\left[\sum_{x^n \in \Sigma^n}\sum_{m} p_{x^n}q_{m|x^n} 2^{\frac{1-\beta}{\beta}\left(S_{\beta}(\rho_{x^n}^{B^nC^n})\right) } \right] \\ 
        & = \log_2|B_1| + \frac{\beta}{1-\beta} \log_2\left[\sum_{x^n \in \Sigma^n} p_{x^n} 2^{\frac{1-\beta}{\beta}\left(S_{\beta}(\rho_{x^n}^{B^nC^n})\right) } \right] \\
        &= \log_2|B_1| + \tS_{\beta}(B^nC^n|X^n)_{\tilde{\rho}_n}\\ 
         &= \log_2|B_1| + \tS_{\beta}(B^nC^n|X^n)_{\rho^{\otimes n}}\\ 
        &= \log_2|B_1| + n\tS_{\beta}(BC|X)_{\rho}. 
    \end{aligned}
\end{equation}
The inequality follows because the quantum R{\'e}nyi entropy is nonnegative. 
Combining Eqs.~\eqref{eq:strong_converse_7}, \eqref{eq:strong_converse_11}, and \eqref{eq:strong_converse_12}, we have Eq.~\eqref{eq:qe_bound}. 

\end{proof}

\section{Conclusion}
\label{sec:conclusion}
In this paper, we established the strong converse for visible ensemble-source quantum state redistribution.  
Although an achievable rate region for this task follows from Ref.~\cite{Wakakuwa2022}, 
it was not explicitly discussed in the paper, 
and strong converse of this setting was previously unexplored. 
We fully characterized the strong converse of the rate region involving the qubit, cbit, and entanglement rates.
The key tool is Theorem~\ref{thm:fidelity_bound} based on the R{\'e}nyi entropic approach developed in Ref.~\cite{Leditzky2016} in combination with the extended Uhlmann's theorem~\cite{Wakakuwa2022}, where we upper-bound the fidelity of the original and resulting states by R{\'e}nyi entropies. 
These bounds imply the strong converse directly: whenever the rates lie outside the achievable region, the fidelity decays exponentially to zero. 
The approach developed here may also be useful for proving strong converses for other quantum information-processing tasks involving ensemble sources. 
For example, Ref.~\cite{Khanian2022b} investigated strong converse bounds for mixed-state compression, and Ref.~\cite{kuroiwa2026exponentialstrongconverseblind} subsequently established an exponential strong converse for blind compression. 
Our method may offer a simpler route to these results. 
More broadly, we hope that this work contributes to a better understanding of strong converse phenomena across a wide range of quantum information-processing tasks.

\begin{acknowledgments}
We thank Debbie Leung for constructive advice on the direction of this work. 
The author is supported by a Mike and Ophelia Lazaridis Fellowship, a Funai Overseas Scholarship, a Perimeter Residency Doctoral Award, and an NSERC discovery grant.  
\end{acknowledgments}

\paragraph*{Use of artificial intelligence.}
The author obtained all original results presented in this work, developed their proofs, and wrote the manuscript. 
During revision, the author used OpenAI's GPT-5.6 Sol for proofreading and for suggestions on English phrasing. 
The author takes full responsibility for the final manuscript.

\bibliographystyle{apsrmp4-2}
\bibliography{visibleQSR}

\appendix 
\section{Proof of the extended Uhlmann's theorem}
\label{appendix:proof_extended_uhlmann}
In this section, we give a proof of the extended Uhlmann theorem (Lemma~\ref{lem:extended_uhlmann}), which was shown in Ref.~\cite{Wakakuwa2022}. 
In fact, there appears to be a slight logical gap in Eq.~(412) of Ref.~\cite{Wakakuwa2022}; the absolute value should enclose the entire sum. 
An appropriate choice of the purification in Eq.~(411) resolves the issue. 
The proof below makes this point explicit.

Here, we restate the lemma for readability. 
\renewcommand{\thetheorem}{\Alph{section}.\arabic{theorem}}
\setcounter{theorem}{0}
\begin{lemma}[Extended Uhlmann's Theorem~\cite{Wakakuwa2022}]
    Let $\rho^{ABX}$ be a quantum-classical state defined as 
    \begin{equation*}
        \rho^{ABX} \coloneqq \sum_{x\in\Sigma} p_x \proj{\rho_x}{\rho_x}^{AB} \otimes \proj{x}{x}^{X}, 
    \end{equation*}
    with purification 
    \begin{equation*}
        \ket{\rho}^{ABXX'} \coloneqq \sum_{x\in\Sigma} \sqrt{p_x} \ket{\rho_x}^{AB}\ket{x}^{X}\ket{x}^{X'}. 
    \end{equation*}
    Let $U^{AB\to \hat{A}\hat{B}E}$ be an isometry. 
    Define 
    \begin{align*}
        \ket{\sigma}^{\hat{A}\hat{B}EXX'} &\coloneqq  \sum_{x\in\Sigma} \sqrt{p_x}\ket{\sigma_x}^{\hat{A}\hat{B}E}\ket{x}^{X}\ket{x}^{X'} \coloneqq \sum_{x\in\Sigma} \sqrt{p_x}\left(U^{AB\to \hat{A}\hat{B}E}\ket{\rho_x}^{AB}\right)\ket{x}^{X}\ket{x}^{X'}.  
    \end{align*}
Then, there exists a collection of pure states $\{\ket{\phi_x}^{E}\}_{x\in\Sigma}$ such that 
\begin{equation*}
    \fidelity(\rho^{ABX}, \sigma^{\hat{A}\hat{B}X}) = \fidelity(\proj{\tilde{\rho}}{\tilde{\rho}}^{ABEXX'}, \proj{\sigma}{\sigma}^{\hat{A}\hat{B}EXX'}) (= |\braket{\tilde{\rho}|\sigma}|)
\end{equation*}
with 
\begin{equation*}
    \ket{\tilde{\rho}}^{ABEXX'} \coloneqq \sum_{x\in\Sigma} \sqrt{p_x} \ket{\rho_x}^{AB}\ket{\phi_x}^{E}\ket{x}^{X}\ket{x}^{X'}. 
\end{equation*}
\end{lemma}

\begin{proof}
    An arbitrary purification $\ket{\rho'}^{ABEXX'}$ of $\rho^{ABX}$ into $ABEXX'$ can be written as 
    \begin{equation*}
        \ket{\rho'}^{ABEXX'} = \sum_{x\in\Sigma} \sqrt{p_x} \ket{\rho_x}^{AB} \ket{x}^{X} \ket{\xi_x}^{EX'}
    \end{equation*}
    using a collection of pairwise orthonormal states $\{\ket{\xi_x}^{EX'}\}_{x\in\Sigma}$.  
Then, 
\begin{equation*}
    \braket{\rho'|\sigma} = \sum_{x \in \Sigma} p_x \left(\bra{\rho_x}\bra{\xi_x}\right)\left(\ket{\sigma_x}\ket{x}\right). 
\end{equation*}
 By the Uhlmann theorem (Lemma~\ref{lem:uhlmann}), we have 
\begin{align}
    \fidelity(\rho^{ABX}, \sigma^{\hat{A}\hat{B}X}) 
    &= 
    \max_{\ket{\rho'}^{ABEXX'}:\tr_{EX'}[\proj{\rho'}{\rho'}^{ABEXX'}] = \rho^{ABX}}  |\braket{\rho'|\sigma}| \nonumber \\ 
    &= 
    \max_{\{\ket{\xi_x}^{EX'}\}:\mathrm{orthonormal}} 
    \left|\sum_{x \in \Sigma} p_x \left(\bra{\rho_x}\bra{\xi_x}\right)\left(\ket{\sigma_x}\ket{x}\right)\right|
    \nonumber \\ 
    &\leq \max_{\{\ket{\xi_x}^{EX'}\}:\mathrm{orthonormal}} 
    \sum_{x \in \Sigma} p_x \left|\left(\bra{\rho_x}\bra{\xi_x}\right)\left(\ket{\sigma_x}\ket{x}\right)\right|
    \nonumber\\
    \label{eq:ext_uhl_1}
    &\leq \sum_{x \in \Sigma} p_x \max_{\ket{\xi_x}^{EX'}}\left|\left(\bra{\rho_x}\bra{\xi_x}\right)\left(\ket{\sigma_x}\ket{x}\right)\right|. 
\end{align}
Fix $x\in\Sigma$, and consider 
\begin{equation*}    
\max_{\ket{\xi_x}}\left|\left(\bra{\rho_x}\bra{\xi_x}\right)\left(\ket{\sigma_x}\ket{x}\right)\right|. 
\end{equation*}
This maximum is achieved by 
\begin{equation*}
    \ket{\xi_x}^{EX'} = \ket{\phi_x}^{E}\ket{x}^{X'}
\end{equation*}
with some pure state $\ket{\phi_x}^{E}$.  
Since $\{\ket{\phi_x}^{E}\ket{x}^{X'}\}_{x\in\Sigma}$ constructed this way is pairwise orthonormal, it turns out that the second inequality in Eq.~\eqref{eq:ext_uhl_1} holds with equality. 
In addition, we may assume $\left(\bra{\rho_x}\bra{\phi_x}\bra{x}\right)\left(\ket{\sigma_x}\ket{x}\right)$ is real and nonnegative for each $x$ by choosing the phase of $\ket{\phi_x}^{E}$ appropriately. 
In this case, $\braket{\rho'|\sigma}$ is also positive, and the first inequality also holds with equality. 
Hence, the maximum is attained by this collection $\{\ket{\xi_x}^{EX'} = \ket{\phi_x}^{E}\ket{x}^{X'}\}_{x\in\Sigma}$. 
Defining
\begin{equation*}
    \ket{\tilde{\rho}}^{ABEXX'} = \sum_{x\in\Sigma} \sqrt{p_x} \ket{\rho_x}^{AB}\ket{\phi_x}^{E}\ket{x}^{X}\ket{x}^{X'}
\end{equation*}
with $\{\ket{\xi_x}^{EX'} = \ket{\phi_x}^{E}\ket{x}^{X'}\}_{x\in\Sigma}$, we have 
\begin{equation*}
     \fidelity(\rho^{ABX}, \sigma^{\hat{A}\hat{B}X}) = \braket{\tilde{\rho}|\sigma}, 
\end{equation*}
which completes the proof. 
\end{proof}

\section{Baseline protocol for visible ensemble-source quantum state redistribution}
\label{appendix:naive_protocol}
In this section, we examine a baseline achievable protocol of visible state redistribution. 
A natural baseline is to send the label classically and then apply conventional quantum state redistribution. 
The question is if this straightforward protocol is optimal in general. 
Here, we demonstrate this is not the case unfortunately; this straightforward protocol cannot achieve the optimal rate depicted in the rate region of Proposition~\ref{claim:QSR} in general. 
In particular, we see that this strategy does not necessarily attain the optimal cbit rate. 
We use the notation from Sec.~\ref{sec:visible_state_redistribution}. 

The outline of this protocol is:  
\begin{enumerate}
    \item The sender Alice sends the label $x^n$ to the receiver Bob classically. 
    \item Alice and Bob perform the optimal quantum state redistribution protocol of Refs.~\cite{Devetak2008a,Yard2009} conditionally on $x^n$. 
\end{enumerate}
This protocol yields 
\begin{align}
    q &= \frac{1}{2}\left(S(C|BX)_{\rho} + S(C|AX)_{\rho}\right), \\
    c &= S(X),\\
    e &= \frac{1}{2}\left(S(C|BX)_{\rho} - S(C|AX)_{\rho}\right). 
\end{align}
Now, recall the optimal rate region is 
    \begin{align}
    2q + c &\geq S(C|B)_{\rho} + S(C|AX)_{\rho}, \\ 
    q + c + e &\geq S(C|B)_{\rho}, \\ 
    q + e &\geq S(C|BX)_{\rho}. 
    \end{align} 
Solving the simultaneous equality conditions gives
\begin{align}
    q &= \frac{1}{2}\left(S(C|BX)_{\rho} + S(C|AX)_{\rho}\right), \\
    c &= S(C|B)_{\rho} - S(C|BX)_{\rho},\\
    e &= \frac{1}{2}\left(S(C|BX)_{\rho} - S(C|AX)_{\rho}\right). 
\end{align}
Thus the qubit and net entanglement rates agree, but the cbit rates differ by 
\begin{align*}
    S(X) - (S(C|B)_{\rho} - S(C|BX)_{\rho})
    &= I(X:B)_{\rho} + S(X|CB)_{\rho}. 
\end{align*}
Since the quantum mutual information is always nonnegative~\cite{Wilde2017} and the quantum conditional entropy is nonnegative for separable states~\cite{Cerf1999}, this quantity is always nonnegative, and it is strictly positive whenever either term is positive.

At these qubit and net entanglement rates, the minimum cbit rate is 
\begin{equation*}
    S(C|B)_{\rho} - S(C|BX)_{\rho} = I(C:X|B)_{\rho}. 
\end{equation*}
Thus it quantifies the conditional correlation between the label $X$ and the transmitted system $C$, given Bob’s system $B$. 
This identity suggests that the partial bi-decoupling construction of Ref.~\cite{Wakakuwa2022} uses systems $B$ and $C$ as side information when conveying the label while simultaneously redistributing the target system $C$ conditionally on the label.
\end{document}